\documentclass{optica-article}

\journal{opticajournal} 

\articletype{Research Article}

\usepackage{xcolor}
\usepackage{booktabs}
\usepackage{lineno}
\usepackage{amsmath}
\usepackage{siunitx}
\newcommand{\mnum}[1]{%
  \ifdim #1pt<0pt
    #1%
  \else
    \phantom{-}#1%
  \fi
}

\begin{document}

\title{Photonic implementation of the coexistence between Hardy nonlocality and KCBS contextuality enabled by local compatibility}

\author{Haoran He,\authormark{1} Dongkai Zhang,\authormark{2,3} Lixiang Chen\authormark{1,4}}

\address{\authormark{1}Department of Physics, Xiamen University, Xiamen 361005, China\\
\authormark{2}College of Information Science and Engineering, Fujian Provincial Key Laboratory of Light Propagation and Transformation, Huaqiao University, Xiamen 361021, China\\
\authormark{3}zhangdk@hqu.edu.cn\\
\authormark{4}chenlx@xmu.edu.cn}



\begin{abstract*} 
Hardy nonlocality and Klyachko–Can–Binicioğlu–Shumovsky (KCBS) contextuality represent two distinct forms of quantum nonclassicality, and their possible coexistence in a single physical system remains an important question. Here, we investigate the relationship between Hardy nonlocality and KCBS contextuality within a unified bipartite quantum scenario. We show that the standard Hardy constraints impose a monogamy relation that prevents the simultaneous observation of Hardy nonlocality and KCBS contextuality. By incorporating locally compatible measurements into the Hardy test, we demonstrate that this restriction can be removed, allowing both phenomena to coexist in a single quantum realization. Furthermore, we propose a feasible photonic implementation based on polarization–path entangled photons and sequential compatible measurements, where the corresponding Hardy fraction and KCBS value can be simultaneously reconstructed. Our results reveal that the operational structure of local measurements plays a crucial role in enabling the coexistence of nonlocality and contextuality, providing an experimentally feasible route for exploring their coexistence in optical systems.
\end{abstract*}

\section{\label{Intro}Introduction}
Nonlocality and contextuality are two fundamental manifestations of quantum nonclassicality. Nonlocality concerns correlations between spatially separated parties that cannot be reproduced by any local hidden-variable (LHV) model, in which the response of each party depends only on its local measurement choice and a shared hidden variable \cite{Bell.1964,BellRMP.2014}. Contextuality concerns measurement statistics that cannot be reproduced by any noncontextual hidden-variable (NCHV) model, in which the outcome assigned to a measurement is independent of which other compatible measurements are jointly performed with it \cite{KS.1968,KSRMP.2022}. Although the two phenomena arise in different operational settings, they are closely related and may be viewed as complementary manifestations of the incompatibility between quantum theory and classical hidden-variable descriptions\cite{AB.NJP2011,CSW.PRL2014}.

Nonlocality is commonly certified through violations of Bell inequalities\cite{Bell.1964}, but it can also be demonstrated through Hardy's paradox \cite{Hardy.PRL1992,Hardy.PRL1993}. Hardy's argument replaces an inequality violation by a set of zero-probability constraints that, under local realism, logically forbid a particular joint event, while quantum theory assigns that event a nonzero probability. This inequality-free form of nonlocality was described by Mermin as "the best version of Bell's theorem" \cite{HardyBest.1995}, and has subsequently been generalized\cite{HardyLadder.PRL1997,HardyGen.PRL2018,HardyMSHD.PRA2018} and experimentally tested in a variety of photonic systems\cite{JRT.PLA1995,VG.PRA2011,CLX.OE2012,CLX.PRA2017,ZDK.PRA2020,ZDK.PRA2022}. Contextuality, on the other hand, can already be revealed in a single qutrit through the Klyachko--Can--Binicioğlu--Shumovsky (KCBS) inequality \cite{KCBS.PRL2008,KCBSexp.Nature2011}, which constrains correlations among five cyclically compatible dichotomic measurements. Hardy’s logical approach has also been applied to contextuality, showing how specific probability constraints lead to a logical contradiction with noncontextual models \cite{HardyContext}.

An important question is how different forms of quantum nonclassicality can coexist within a single physical realization. Previous studies have shown that different quantum correlations may obey trade-off relations under specific measurement constraints. In particular, violations of the Clauser--Horne--Shimony--Holt (CHSH) inequality and the KCBS inequality were shown to satisfy a monogamy relation, preventing their simultaneous observation\cite{Mono.PRL2014}. Subsequent studies have extended these monogamy relations to more general measurement scenarios within the no-disturbance framework \cite{NDMono} and revealed the role of local contextuality in the monogamy of nonlocal correlations \cite{ConMono}.
However, the CHSH–KCBS monogamy restriction can be relaxed when locally compatible measurements are explicitly incorporated into the operational structure of the Bell scenario\cite{XP.PRL2023}. More recently, residual trade-off relations have been derived in generalized settings\cite{PL.NJP2024}, and the operational connections between contextuality and nonlocality have been further investigated\cite{Cabello.PRL2021,SJQ.PRL2025}. These results indicate that the coexistence of different quantum resources depends strongly on the underlying measurement structure.

Unlike the inequality-based scenarios considered above, Hardy nonlocality is governed by logical zero-probability constraints. Therefore, analyzing the monogamy relation between Hardy nonlocality and KCBS contextuality through these constraints can help clarify the logical origins of monogamy between nonlocality and contextuality, as well as why this monogamy restriction can be lifted when locally compatible measurements are incorporated into nonlocality tests.

Optical systems provide a suitable platform for testing such measurement structures due to their precise state preparation and flexible measurement control. Photonic experiments have demonstrated Bell nonlocality \cite{BellRMP.2014}, state-dependent contextuality \cite{KCBSexp.Nature2011}, and quantum correlations involving compatible measurements \cite{ZX.PRL2016,XP.PRL2023}. However, the coexistence of Hardy nonlocality and KCBS contextuality, especially when local compatibility is incorporated into the measurement framework, remains experimentally unexplored.

In this work, we present a photonic implementation for observing the coexistence between Hardy nonlocality and KCBS contextuality enabled by local compatibility. In the standard scenario, we analytically prove that the first two Hardy zero-probability conditions alone are sufficient to enforce the KCBS noncontextual bound on one party’s local marginal behavior, thereby preventing the simultaneous observation of Hardy nonlocality and KCBS contextuality. We further employ the Navascués--Pironio--Acín (NPA) hierarchy to characterize the trade-off between the Hardy fraction and the KCBS value. By extending the measurement scenario to allow Bob to perform compatible KCBS measurements, we construct explicit qubit--qutrit states and measurement settings exhibiting both Hardy nonlocality and KCBS contextuality. Finally, we propose a polarization--path photonic implementation based on entangled photons and sequential compatible measurements, where the required correlations can be simultaneously observed from coincidence measurements.

\section{\label{oldScen} Scenarios and Definitions}
\subsection{Measurement scenarios}

We consider a bipartite quantum system in which Alice can perform either measurement \(A_i\), with \(i\in\{1,2\}\), while Bob can perform one of the measurements \(B_j\), with \(j\in\{1,\ldots,5\}\). All measurements have outcomes in \(\{+1,-1\}\). Their respective outcomes are denoted by \(a,b\in\{+1,-1\}\).

\begin{figure}[htbp]
\centering\includegraphics[width=7cm]{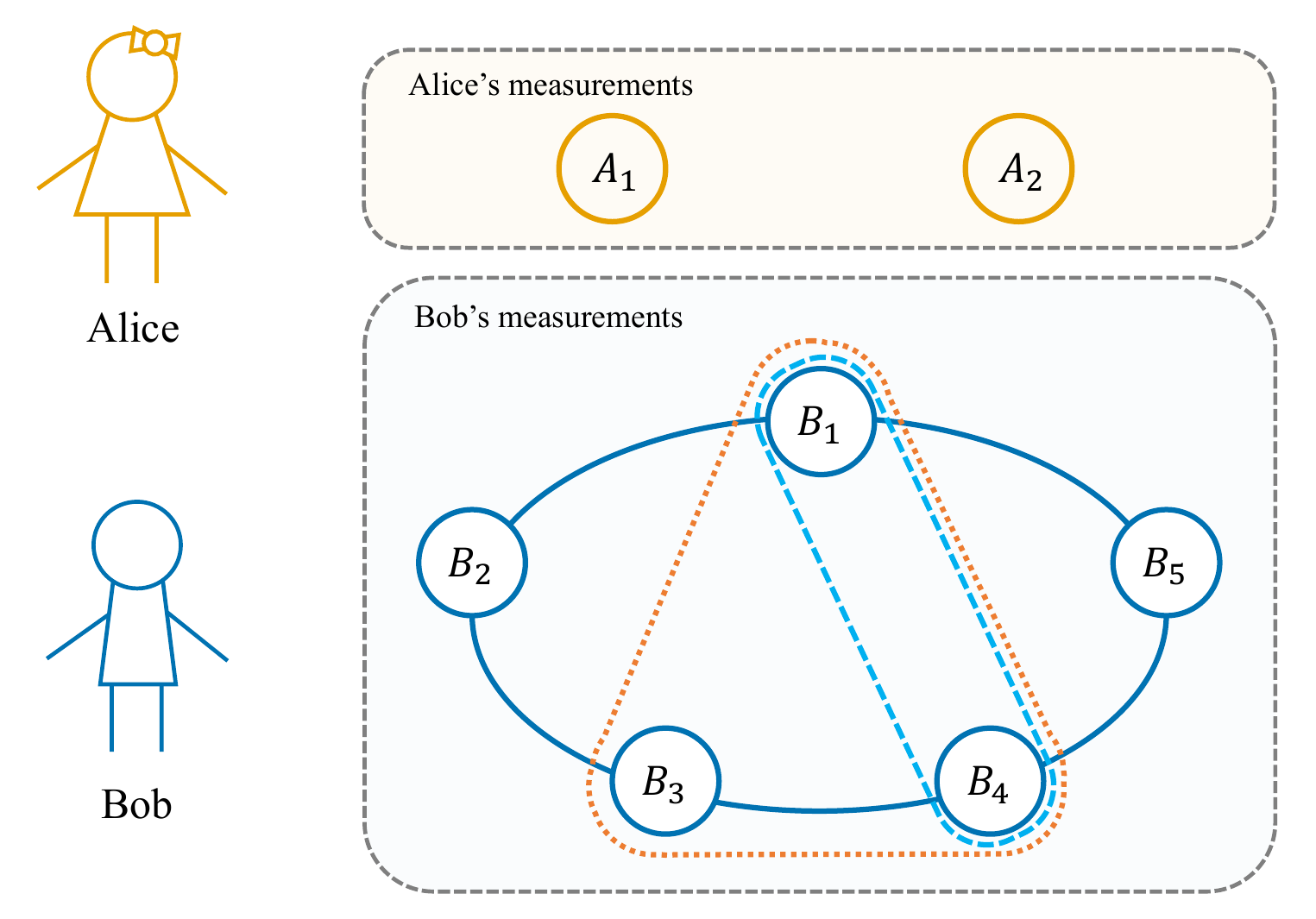}
\caption{\label{fig.scenario} Compatibility graph for the standard and extended Hardy--KCBS scenarios. Solid edges connect compatible measurements. The blue and yellow dashed contours indicate Bob's measurement settings in the standard and extended Hardy tests, respectively. Bipartite compatibility relations between Alice's and Bob's measurements are omitted for clarity.}
\end{figure}

A \textit{measurement context} is a set of compatible measurements that can be jointly implemented within a single experimental run, with a well-defined outcome obtained for each measurement. In our scenario, Bob’s five measurements are required to obey a five-cycle compatibility structure. Defining \(C_j:=\{B_j,B_{j+1}\},\) Bob’s set of measurement contexts is
\(\mathcal C=\{C_1,C_2,C_3,C_4,C_5\}\). That is, adjacent measurements in the cycle are compatible, whereas nonadjacent measurements are incompatible. The corresponding compatibility structure is illustrated in Fig.~\ref{fig.scenario}.

When Bob selects the context \(C_j\), he jointly performs \(B_j\) and \(B_{j+1}\) and obtains an ordered outcome pair \(\mathbf b=(b,b')\in\{+1,-1\}^2,\) where \(b\) and \(b'\) are the outcomes of \(B_j\) and \(B_{j+1}\), respectively. 
For a shared state \(\rho_{AB}\), let \(M^{A_i}_a\) denote the projector associated with outcome \(a\) of Alice’s measurement \(A_i\), and let \(N^{B_j}_b\) denote the projector associated with outcome \(b\) of Bob’s measurement \(B_j\). In our five-cycle measurement setting, the rank-one projectors associated with the \(+1\) outcomes of adjacent measurements are orthogonal to each other. We therefore define the joint projector associated with the context \(C_j\) and the outcome pair \(\mathbf b=(b,b')\) as
\(N^{C_j}_{\mathbf b}:=N^{B_j}_bN^{B_{j+1}}_{b'}.\) The corresponding quantum behavior is then given by Born’s rule:
\begin{equation}
    P(a,\mathbf b\mid A_i,C_j)=\operatorname{Tr}\!\left[\rho_{AB}\left(M^{A_i}_a\otimes N^{C_j}_{\mathbf b}\right)\right].
\end{equation}

The no-disturbance condition requires the marginal statistics associated with \(B_j\) to be independent of whether \(B_j\) is jointly measured in the context \(C_{j-1}\) or \(C_j\). At the level of the bipartite behavior, this condition reads
\begin{equation}
     \sum_{b'=\pm1}P\bigl(a,\mathbf b=(b,b')\mid A_i,C_j\bigr) 
    =\sum_{b'=\pm1}P\bigl(a,\mathbf b=(b',b)\mid A_i,C_{j-1}\bigr) 
    \equiv P(a,b\mid A_i,B_j).
\end{equation}
Thus, \(P(a,b\mid A_i,B_j)\) is the context-independent marginal behavior associated with the individual measurement \(B_j\). From the Born's rule:
\begin{equation}
    P(a,b|A_i,B_j) = \operatorname{Tr}\!\left[\rho_{AB}\left(M^{A_i}_a\otimes N^{B_j}_b\right)\right].
\end{equation}
The no-signaling condition ensures that
\begin{equation}
    P_B(\mathbf b\mid C_j):=\sum_aP(a,\mathbf b\mid A_i,C_j)
\end{equation}
is independent of Alice’s measurement choice \(A_i\). The marginal probability that Bob obtains outcome \(b\) from measurement \(B_j\) can be obtained from the context \(C_j\). From the no-disturbance condition, we can obtain:
\begin{equation}
    P_B(b\mid B_j) :=\sum_{b'=\pm1}P_B\bigl(\mathbf b=(b,b')\mid C_j\bigr)
\end{equation}

Following Ref.~\cite{TT.PRA2019}, we distinguish between the standard and extended Hardy–KCBS scenarios according to the local outputs available to the Hardy test. In the standard scenario, the Hardy test uses only individual-measurement outcomes \(P(a,b\mid A_i,B_j)\). In the extended scenario, the joint output of a compatible context \(P(a,\mathbf b\mid A_i,C_j)\) is also allowed to enter the Hardy test.

\subsection{Hardy nonlocality and KCBS contextuality}

We first introduce Hardy’s paradox in the standard scenario, where Alice chooses measurements \(A_1\) and \(A_2\) and Bob chooses measurements \(B_1\) and \(B_4\). The paradox is specified by the following three zero-probability conditions\cite{Hardy.PRL1993}: 
\begin{subequations}
\begin{align}
P(+1,+1|A_1,B_1)&=0, \label{sthd1}\\
P(-1,+1|A_1,B_4)&=0, \label{sthd2}\\
P(+1,-1|A_2,B_1)&=0. \label{sthd3}
\end{align}
\end{subequations}
For any LHV model, these conditions imply that the Hardy fraction \(P_\mathrm H = P(A_2=+1,B_4=+1)\) must be zero. Quantum theory, however, allows the Hardy fraction to be positive,
\begin{equation}
P_{\mathrm H} = P(+1,+1|A_2,B_4) \overset{\mathrm{LHV}}{=}0, \qquad P_{\mathrm H}\overset{\mathrm{QM}}{>}0.
\label{sthd4}
\end{equation}
Therefore, a positive \(P_{\mathrm H}\) witnesses nonlocal correlations between Alice and Bob without invoking a Bell inequality. For the standard two-setting Hardy paradox, the maximum quantum fraction is\cite{RR.PRL2012}
\begin{equation}
    P_{\mathrm H}^{\max} = \frac{5\sqrt{5}-11}{2}.
\end{equation}
We refer to the construction Eqs.~\eqref{sthd1}-\eqref{sthd4} as the \textit{standard Hardy test}, and to the resulting nonlocality as \textit{standard Hardy nonlocality}.

We next consider the extended scenario. Specifically, we consider the context \(C_3=\{B_3,B_4\}.\) When \(C_3\) is selected, Bob obtains the joint outcome \(\mathbf b=(b,b')\), where \(b\) and \(b'\) are the outcomes of \(B_3\) and \(B_4\), respectively. We define the coarse-grained outcome as \(\widetilde b := b\cdot b'\), and its associated effective dichotomic observable as \(\widetilde B_{34}:=B_3B_4\). The joint probability \(P(a,\widetilde b\mid A_i,\widetilde B_{34})\) denotes the probability that Alice obtains outcome \(a\) from measurement \(A_i\) and that the product of Bob’s outcomes for \(B_3\) and \(B_4\) is \(\widetilde b\), i.e.,
\begin{equation}
    P(a,\widetilde b\mid A_i,\widetilde B_{34}):=\sum_{\substack{b,b'=\pm1\\b\cdot b'=\widetilde b}}P\bigl(a,\mathbf b=(b,b') \mid A_i,C_3 \bigr).
\end{equation}
Using \(B_1\) and \(\widetilde B_{34}\) as Bob’s two inputs, the extended Hardy test is specified by
\begin{subequations}
\begin{align}
P(+1,+1|A_1,B_1)&=0, \label{exhd1}\\
P(-1,+1|A_1,\widetilde B_{34})&=0, \label{exhd2}\\
P(+1,-1|A_2,B_1)&=0. \label{exhd3}
\end{align}
\end{subequations}
Quantum theory allows the corresponding Hardy fraction to satisfy
\begin{equation}
    P_{\mathrm H} \equiv P(+1,+1|A_2,\widetilde{B}_{34}) \overset{\mathrm{QM}}{>} 0,
    \label{exhd4}
\end{equation}
whereas any local hidden-variable model necessarily predicts
 \(P_{\mathrm H}\overset{\mathrm{LHV}}{=}0.\)
We refer to the nonlocality witnessed by Eqs.~\eqref{exhd1}-\eqref{exhd4} as \textit{extended Hardy nonlocality}.

We next consider KCBS contextuality in Bob’s local marginal behavior. In a noncontextual hidden-variable (NCHV) model, the response assigned to each measurement \(B_j\) depends only on the measurement itself and the hidden variable, and is independent of the compatible measurement context in which \(B_j\) appears. For the five-cycle compatibility structure considered here, every noncontextual behavior satisfies the KCBS inequality\cite{KCBS.PRL2008}
\begin{equation}
    K\equiv-\sum_{j=1}^{5}\left\langle B_jB_{j+1}\right\rangle\overset{\mathrm{NCHV}}{\leq} 3,
    \label{KCBS}
\end{equation}
where the indices are understood modulo \(5\), and \(\langle B_jB_{j+1}\rangle\) denotes the outcome correlation between the compatible measurements \(B_j\) and \(B_{j+1}\), i.e.,
\begin{equation}
    \langle B_jB_{j+1}\rangle = \sum_{b,b'=\pm1} b \cdot b'P_B(b,b'|B_j,B_{j+1}).
\end{equation}
Quantum theory allows this noncontextual bound to be violated, with the maximum value \(K_{\max}^{\mathrm Q}=4\sqrt{5}-5.\) Thus, a violation \(K>3\) witnesses what we refer to as \textit{KCBS contextuality} in Bob’s marginal behavior.

\section{Theoretical results}
With the standard and extended scenarios defined above, we now present our main results. We first show that, in the standard Hardy scenario, Hardy nonlocality and KCBS contextuality cannot coexist. We then demonstrate that this exclusion is lifted in the extended scenario, where Bob is allowed to jointly implement compatible local measurements.

\subsection{Monogamy in the standard Hardy scenario}

We first investigate whether Hardy nonlocality can coexist with KCBS contextuality in the standard scenario. Our first theoretical result is:

\textit{In the standard scenario, standard Hardy nonlocality and KCBS contextuality cannot occur simultaneously}

In fact, within quantum theory, satisfaction of the first two Hardy zero-probability constraints Eqs.~\eqref{sthd1}-\eqref{sthd2} is already sufficient to enforce the KCBS noncontextual bound \(K\leq 3\). This result admits a direct analytical explanation. By conditioning Bob's local state on the two possible outcomes of Alice's measurement \(A_1\), the two Hardy constraints separately restrict the corresponding conditional KCBS values to \(K\leq 3\). Their convex mixture therefore also satisfies the same bound. The complete analytical derivation is presented in Appendix~\ref{app:standard_proof}.

To further show the relation between the Hardy fraction and Bob's KCBS value, we consider an optimization problem below:
\begin{equation}
\begin{aligned}
\text{maximize } \quad
& P(+1,+1|A_2,B_4) \\
\text{such that } \quad
& P(+1,+1|A_1,B_1)=0, \\
& P(-1,+1|A_1,B_4)=0, \\
& P(+1,-1|A_2,B_1)=0, \\
& -\sum_{j=1}^5
\langle B_jB_{j+1}\rangle
=K.
\end{aligned}
\label{optst}
\end{equation}
We solve this optimization problem using the third level of the Navascués--Pironio--Acín (NPA) hierarchy~\cite{NPA.NJP2008}. The NPA relaxations are constructed using ncpol2sdpa\cite{ncpol2sdpa} and solved with MOSEK\cite{mosek}. The tolerances for primal feasibility, dual feasibility, and relative gap are all \(10^{-8}\). As the NPA hierarchy provides outer approximations to the quantum set, the resulting curve gives a numerical upper bound on the quantum-achievable Hardy fraction for each fixed KCBS value in the standard scenario.

\begin{figure}[t]
\centering\includegraphics[width=7cm]{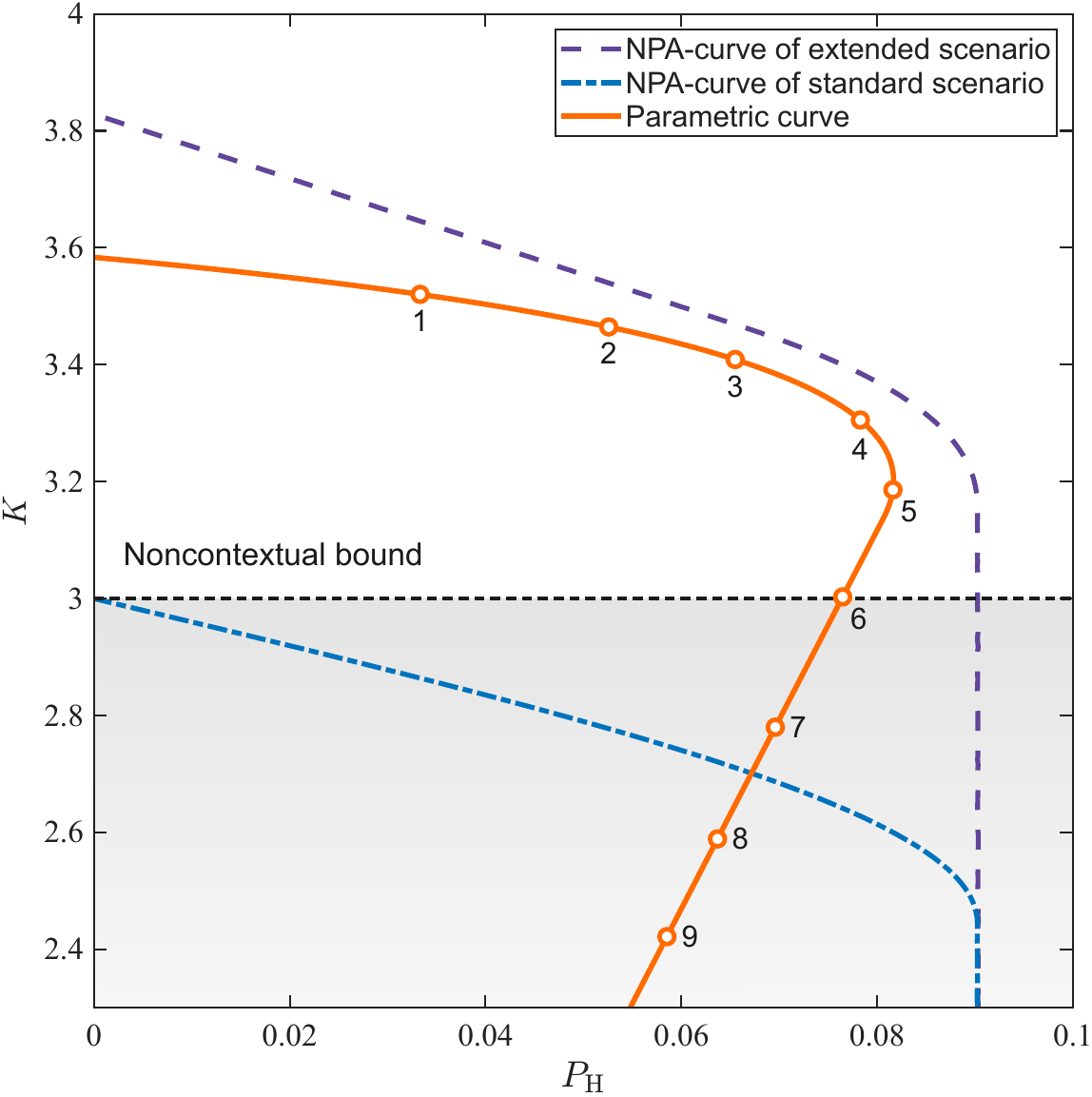}
\caption{\label{fig.result} Relation between Hardy fraction and KCBS contextuality in the standard and extended scenarios. The blue dash-dot curve is the third-level NPA upper bound on the Hardy probability in the standard scenario, showing that standard Hardy nonlocality disappears once Bob's KCBS value exceeds the noncontextual bound \(K=3\). The purple dashed curve is the corresponding third-level NPA outer bound for the extended scenario. The solid orange curve represents explicit achievable quantum realizations obtained from the parametrized family of states and measurements in Eq.~\eqref{optet}. The representative points labeled \(1,2,\dots,9\) correspond to the parameter sets listed in Table~\ref{tab.data}. The horizontal black dashed line marks the noncontextual bound of the KCBS inequality.}
\end{figure}

The preceding result establishes a monogamy relation between Hardy nonlocality and KCBS contextuality within the standard scenario. This raises the question of whether the exclusion persists when Bob's single measurement in the Hardy test is replaced by a pair of compatible local measurements performed within the same run, with the product of their outcomes entering the Hardy conditions. We now show that this monogamy relation disappears in the extended scenario.

\subsection{Removing the monogamy via local compatible measurements}

We now consider the extended scenario. Our second main result is:

\textit{In the extended scenario, there exist quantum behaviors that simultaneously exhibit extended Hardy nonlocality and KCBS contextuality.}

We demonstrate this result constructively using a parametrized family of bipartite quantum states and Alice's measurements, together with a fixed KCBS measurement set on Bob's side.

We consider a bipartite quantum system in which Alice holds a qubit and Bob holds a qutrit, with computational bases \(\{|0\rangle,|1\rangle\}\) and \(\{|0\rangle,|1\rangle,|2\rangle\}\), respectively. The shared state is written as
\begin{eqnarray}
    |\Psi\rangle=\sum_{m=0}^1\sum_{n=0}^2 c_{mn}\,|m\rangle_A |n\rangle_B,
    \label{state}
\end{eqnarray}
where the coefficients \(c_{mn}\) are taken to be real, and satisfy the normalization condition \(\sum^1_{m=0}\sum^2_{n=0}c_{mn}=1\). Alice's two dichotomic observables are chosen as
\begin{eqnarray}
A_i=2|a_i\rangle\langle a_i|-\mathbb{I},\qquad i\in\{1,2\},
\label{Ai}
\end{eqnarray}
with
\begin{eqnarray}
|a_i\rangle=\sin(\alpha_i)|0\rangle+\cos(\alpha_i)|1\rangle,
\label{ai}
\end{eqnarray}
so that the associated von Neumann projection operators are
\begin{eqnarray}
M_{+1}^{A_i}=|a_i\rangle\langle a_i|,\qquad M_{-1}^{A_i}=\mathbb{I}-M_{+1}^{A_i}.
\label{projAi}
\end{eqnarray}
Bob's five dichotomic observables are chosen as
\begin{eqnarray}
B_j=2|b_j\rangle\langle b_j|-\mathbb{I},
\qquad j\in\{1,2,3,4,5\},
\label{Bj}
\end{eqnarray}
where
\begin{equation}
\begin{aligned}
|b_j\rangle
=
\mathcal{N}\Bigg[
\cos\!\left(\frac{4\pi j}{5}\right)|0\rangle
+\sin\!\left(\frac{4\pi j}{5}\right)|1\rangle
+\sqrt{\cos\!\left(\frac{\pi}{5}\right)}\,|2\rangle
\Bigg],
\end{aligned}
\label{bj}
\end{equation}
and \(\mathcal{N}\) is a normalization constant. By construction,
\begin{eqnarray}
\langle b_j|b_{j+1}\rangle=0,
\end{eqnarray}
so that adjacent observables are compatible, in agreement with the 5-cycle structure. The corresponding projectors are
\begin{eqnarray}
N_{+1}^{B_j}=|b_j\rangle\langle b_j|,
\qquad
N_{-1}^{B_j}=\mathbb{I}-N_{+1}^{B_j}.
\end{eqnarray}
Within this parametrized family, we consider the extended Hardy test in which Bob's single measurement \(B_4\) is replaced by the effective dichotomic observable \(\widetilde{B}_{34}=B_3B_4\) associated with the compatible context \(\{B_3,B_4\}\). For a fixed value \(K\) of Bob's marginal KCBS expression, we define the optimization problem
\begin{equation}
\begin{aligned}
\text{maximize } \quad
& P(+1,+1|A_2,\widetilde{B}_{34}) \\
\text{such that } \quad
& P(+1,+1|A_1,B_1)=0, \\
& P(-1,+1|A_1,\widetilde{B}_{34})=0, \\
& P(+1,-1|A_2,B_1)=0, \\
& -\sum_{j=1}^5\langle B_jB_{j+1} \rangle = K.
\end{aligned}
\label{optet}
\end{equation}
We solve this problem numerically by optimizing over the state coefficients \(c_{mn}\) and Alice's measurement angles
\(\alpha_1\) and \(\alpha_2\) within the above parametrization. The resulting achievable Hardy fraction as a function of \(K\) is shown by the solid orange curve in Fig.~\ref{fig.result}. As the figure shows, there exists a finite parameter region in which the Hardy fraction is strictly positive while Bob's KCBS value exceeds its noncontextual bound, \(K>3\). Therefore, within the extended scenario, one can realize quantum behaviors that simultaneously exhibit extended Hardy nonlocality and KCBS contextuality.

For reference, Table~\ref{tab.data} lists explicit state and measurement parameters corresponding to the representative points labeled \(1,2,\dots,9\) in Fig.~\ref{fig.result}. These explicit solutions provide concrete witnesses of the coexistence asserted in the result.


\begin{table*}[htbp]
\centering
\caption{Parameters of the quantum states and measurements corresponding to the representative points $1,2,\ldots,9$ in Fig.~\ref{fig.result}. Points 1-6 exhibit both a positive extended Hardy fraction and a violation of the KCBS inequality, and therefore demonstrate coexistence. Points 7-9 have a positive extended Hardy fraction but do not violate the KCBS inequality. The coefficients of the corresponding quantum states are represented by the matrix $C=(c_{mn})_{2\times3}$, where the first and second rows correspond to Alice's basis states $|0\rangle_A$ and $|1\rangle_A$, respectively, while the first, second, and third columns correspond to Bob's basis states $|0\rangle_B$, $|1\rangle_B$, and $|2\rangle_B$, respectively. Numerical values are rounded to four decimal places.}
\label{tab.data}
\renewcommand{\arraystretch}{1.35}
\setlength{\tabcolsep}{8pt}
\begin{tabular}{c c c c c c}
\hline
Point
& $P_{\mathrm H}$
& $K$
& $\alpha_1$ (rad)
& $\alpha_2$ (rad)
& $C=(c_{mn})_{2\times3}$ \\
\hline

1
& 0.0333
& 3.5203
& 1.8685
& 2.3263
&
$\begin{pmatrix}
-0.0454 & 0.0330 & -0.4353\\
 0.2813 & -0.2044 & -0.8285
\end{pmatrix}$ \\

2
& 0.0526
& 3.4646
& -1.7126
& 0.8227
&
$\begin{pmatrix}
-0.1358 & 0.0987 & -0.3617\\
-0.2710 & 0.1969 & 0.8537
\end{pmatrix}$ \\

3
& 0.0655
& 3.4089
& -4.4317
& 2.5637
&
$\begin{pmatrix}
-0.1340 & 0.0973 & -0.5179\\
 0.2909 & -0.2113 & -0.7583
\end{pmatrix}$ \\

4
& 0.0783
& 3.3054
& -0.9556
& -1.8112
&
$\begin{pmatrix}
-0.3481 & 0.2529 & 0.1799\\
-0.0349 & 0.0254 & 0.8835
\end{pmatrix}$ \\

5
& 0.0816
& 3.1860
& -0.6302
& -1.6065
&
$\begin{pmatrix}
 0.3585 & -0.2605 & -0.3647\\
-0.1293 &  0.0940 & -0.8031
\end{pmatrix}$ \\

6
& 0.0765
& 3.0029
& -0.2595
& 1.8649
&
$\begin{pmatrix}
 0.2393 & -0.2553 & -0.5850\\
-0.3909 &  0.0152 & -0.6183
\end{pmatrix}$ \\

7
& 0.0696
& 2.7801
& 1.8124
& 0.7951
&
$\begin{pmatrix}
-0.4999 & 0.0428 & -0.2492\\
 0.0433 & 0.2953 &  0.7727
\end{pmatrix}$ \\

8
& 0.0637
& 2.5890
& 0.8177
& 1.8349
&
$\begin{pmatrix}
-0.4128 &  0.1519 &  0.1539\\
-0.3294 & -0.3078 & -0.7613
\end{pmatrix}$ \\

9
& 0.0585
& 2.4219
& 2.2430
& -3.0230
&
$\begin{pmatrix}
0.1924 &  0.5030 & -0.7007\\
0.2787 & -0.2791 & -0.2518
\end{pmatrix}$ \\

\hline
\end{tabular}
\end{table*}

For completeness, we also computed the third-level NPA upper bound for the optimization problem associated with the extended scenario. The result is shown by the purple dashed curve in Fig.~\ref{fig.result}. All explicit numerical points obtained from our construction lie below this outer bound, providing an additional consistency check on the validity of the identified quantum behaviors.

The contrast between the standard and extended scenarios lies in the local outputs available to the Hardy test. Since \(B_3\) and \(B_4\) are compatible, their joint measurement produces an outcome pair \((b,b')\), whose product \(\widetilde b=b\cdot b'\) defines the effective dichotomic observable
\begin{equation}
\widetilde{B}_{34}=B_3B_4=\mathbb{I}-2|b_3\rangle\langle b_3|-2|b_4\rangle\langle b_4|=2|b_{34}^{\perp}\rangle\langle b_{34}^{\perp}|-\mathbb{I},
\label{B34geometry}
\end{equation}
where \(|b_{34}^{\perp}\rangle\) is the normalized state orthogonal to both \(|b_3\rangle\) and \(|b_4\rangle\), i.e. \(|b_{34}^{\perp}\rangle\langle b_{34}^{\perp}|=\mathbb{I}-|b_3\rangle\langle b_3|-|b_4\rangle\langle b_4|\). Thus, the compatible context \(\{B_3,B_4\}\) contributes to the Hardy test through a dichotomic output obtained by coarse-graining its joint outcomes, and modifies how the Hardy constraints restrict Bob’s KCBS behavior, allowing a positive Hardy fraction to coexist with a violation of the KCBS inequality. 

\section{Polarization--path photonic implementation of Hardy--KCBS coexistence}
\begin{figure}[htbp]
\centering\includegraphics[width=13cm]{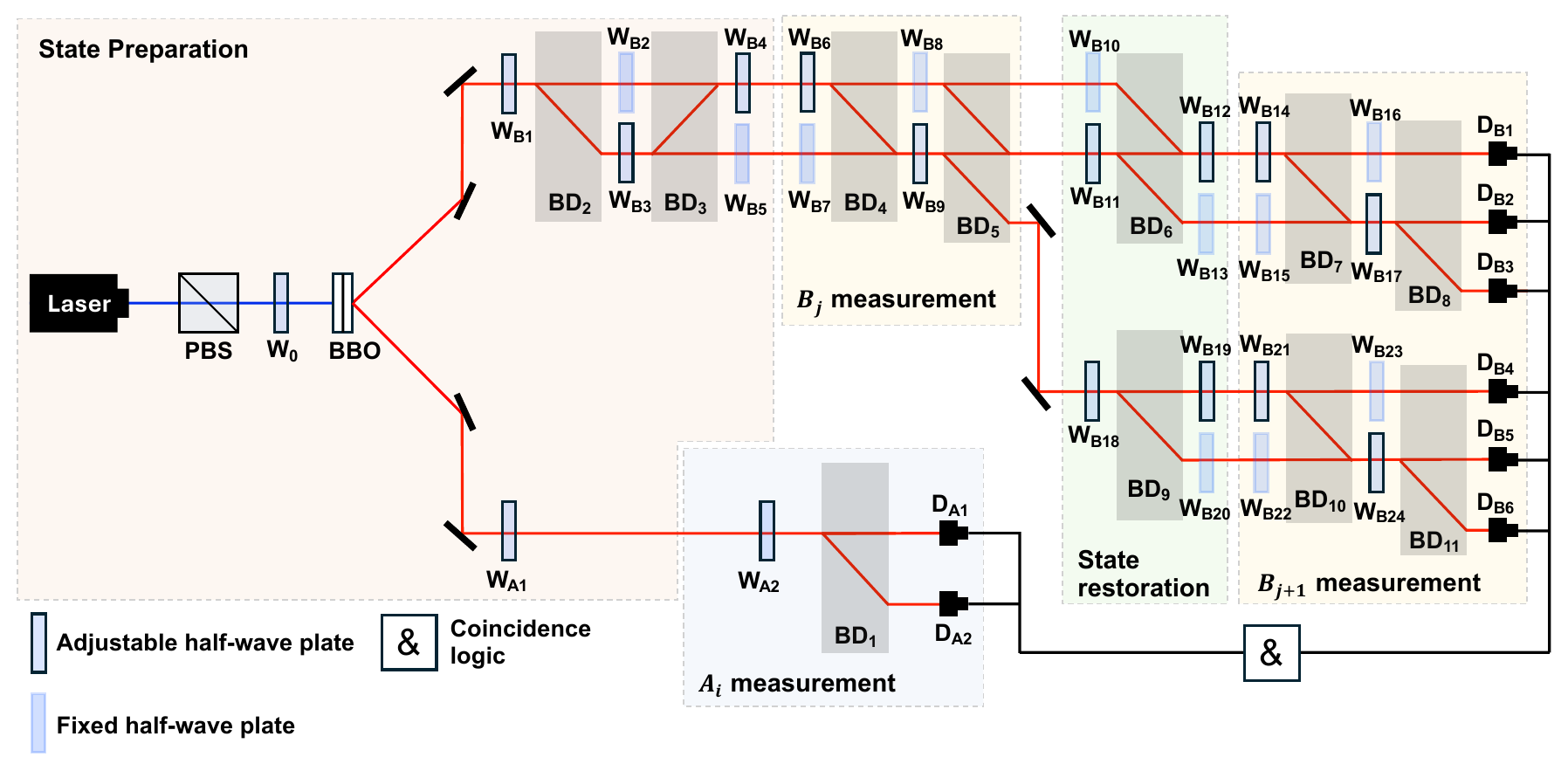}
\caption{\label{fig.setup} Schematic of the proposed polarization--path implementation for testing the coexistence of Hardy nonlocality and KCBS contextuality. The abbreviations used in the figure are defined as follows: PBS, polarizing beam splitter; BD, beam displacer; W, half-wave plate; D, single-photon detector; BBO, beta-barium borate crystal.}
\end{figure}

To illustrate a possible photonic test of the coexistence predicted above, we propose the polarization--path implementation shown in Fig.~\ref{fig.setup}. The scheme is adapted from the experimentally demonstrated qubit--qutrit sequential-measurement architecture of Ref.~\cite{XP.PRL2023}, with an extended state-preparation module capable of preparing the general real qubit--qutrit states required by our construction. Unlike previous photonic demonstrations based on CHSH-type Bell inequalities, the present implementation targets Hardy nonlocality, where the nonlocal feature is characterized by logical zero-probability constraints rather than correlation inequalities. In particular, the key additional operation is the incorporation of the joint output of the compatible context \(\{B_3,B_4\}\) into the Hardy test, which realizes the local-compatibility-assisted coexistence predicted in the extended scenario.

In a possible implementation, a pair of polarization-entangled photons could be generated via frequency-degenerate type-I spontaneous parametric down-conversion (SPDC) in two orthogonally oriented $\beta$-barium borate (BBO) crystals placed in optical contact. One photon would be directed to Alice and the other to Bob. Alice’s qubit would be encoded in the polarization degree of freedom according to
\[
    |0\rangle_A\equiv |H\rangle_A,
    \qquad
    |1\rangle_A\equiv |V\rangle_A.
\]
Bob’s qutrit would be jointly encoded in the path and polarization degrees of freedom as
\[
    |0\rangle_B\equiv |UH\rangle_B,
    \qquad
    |1\rangle_B\equiv |UV\rangle_B,
    \qquad
    |2\rangle_B\equiv |DH\rangle_B,
\]
where \(U\) and \(D\) denote the upper and lower spatial modes, respectively. Under the normalization condition, the real qubit--qutrit state in Eq.~\eqref{state} contains five independent continuous parameters, which correspond to the optimized state coefficients identified in the extended Hardy scenario and can be controlled by five adjustable half-wave plates in the preparation module.

To demonstrate the feasibility of the proposed experimental scheme explicitly, we take point 3 in Table 1 as a representative example. At this point, the theoretical predictions are \(P_{\mathrm H}=0.0655, K=3.4089,\) corresponding to both a relatively large Hardy fraction and a clear violation of the KCBS inequality.To relate the target state directly to the state-preparation module, we write it in its Schmidt-decomposed form as
\begin{equation}
    |\Psi_3\rangle = 0.9439|u_0\rangle_A|v_0\rangle_B + 0.3303|u_1\rangle_A|v_1\rangle_B,
\end{equation}
where Alice’s Schmidt basis vectors are
\begin{equation}
\begin{aligned}
    |u_0\rangle_A &= 0.4885|0\rangle_A + 0.8726|1\rangle_A, \\
    |u_1\rangle_A &= -0.8726|0\rangle_A + 0.4885|1\rangle_A,
\end{aligned}
\end{equation}
and Bob’s Schmidt basis vectors are
\begin{equation}
    \begin{aligned}
        |v_0\rangle_B &= 0.1996|0\rangle_B - 0.1450|1\rangle_B - 0.9691|2\rangle_B, \\
        |v_1\rangle_B &= 0.7841|0\rangle_B - 0.5695|1\rangle_B + 0.2467|2\rangle_B.
    \end{aligned}
\end{equation}

In the state-preparation module, the half-wave plate \(W_0\) controls the relative amplitudes of the two polarization-entangled components generated by the two orthogonally oriented BBO crystals, thereby producing the Schmidt coefficients \(0.9439\) and \(0.3303\). For the photon sent to Alice, the half-wave plate \(W_{A1}\) implements the local basis transformation
\(|H\rangle_A\longmapsto|u_0\rangle_A, |V\rangle_A\longmapsto|u_1\rangle_A.\)
For the photon sent to Bob, the adjustable half-wave plates \(W_{B1}\), \(W_{B3}\), and \(W_{B4}\), together with the beam displacers \(BD_2\) and \(BD_3\) and the fixed half-wave plates \(W_{B2}\) and \(W_{B5}\), implement the mapping from the polarization degree of freedom to the path-polarization qutrit:
\( |H\rangle_B\longmapsto|v_0\rangle_B,\ |V\rangle_B\longmapsto|v_1\rangle_B.\)
Thus, the five adjustable half-wave plates \(W_0\), \(W_{A1}\), \(W_{B1}\), \(W_{B3}\), and \(W_{B4}\) control the Schmidt coefficients and the local Schmidt bases on Alice’s and Bob’s sides, enabling the preparation of an arbitrary normalized real qubit--qutrit state.

For Alice, the measurement parameters corresponding to point 3 are \(\alpha_1=-4.4317\) and \(\alpha_2=2.5637.\) The measurement bases of the two observables are therefore
\begin{equation}
\begin{aligned}
    |a_1\rangle &= 0.9609|H\rangle-0.2770|V\rangle, \\
    |a_1^\perp\rangle &= -0.2770|H\rangle-0.9609|V\rangle,
\end{aligned}
\end{equation}
and
\begin{equation}
\begin{aligned}
    |a_2\rangle &= 0.5463|H\rangle-0.8376|V\rangle, \\
    |a_2^\perp\rangle &= -0.8376|H\rangle-0.5463|V\rangle.
\end{aligned}
\end{equation}
For the selected measurement setting \(i\in \{1,2\}\), the angle of the half-wave plate \(W_{A2}\) is adjusted to implement
\(|a_i\rangle\longmapsto|H\rangle,\ |a_i^\perp\rangle\longmapsto|V\rangle.\) The beam displacer \(BD_1\) then separates the two polarization modes. The \(|H\rangle\) mode is directed to detector \(D_{A2}\), corresponding to the outcome \(A_i=+1\), whereas the \(|V\rangle\) mode is directed to detector \(D_{A1}\), corresponding to \(A_i=-1\).

On Bob’s side, the nondegenerate \(+1\) eigenvectors of the five KCBS observables, expressed in the ordered optical basis 
\(\bigl(|UH\rangle,|UV\rangle,|DH\rangle\bigr)\) are
\begin{equation}
    \begin{aligned}
    |b_1\rangle &=(-0.6015,\,0.4370,\,0.6687)^T,\\
    |b_2\rangle &= (0.2298,\,-0.7071,\,0.6687)^T,\\
    |b_3\rangle &= (0.2298,\,0.7071,\,0.6687)^T,\\
    |b_4\rangle &= (-0.6015,\,-0.4370,\,0.6687)^T,\\
    |b_5\rangle &= (0.7435,\,0,\,0.6687)^T.
    \end{aligned}
\end{equation}
Here, \(|b_j\rangle\) corresponds to the outcome \(B_j=+1\), while its two-dimensional orthogonal complement corresponds to \(B_j=-1\).

As an example, consider the compatible context required for the extended Hardy test \(C_3=\{B_3,B_4\}\). The first measurement module consists of the adjustable half-wave plates \(W_{B6}\) and \(W_{B9}\), the fixed half-wave plates \(W_{B7}\) and \(W_{B8}\), and the beam displacers \(BD_4\) and \(BD_5\). By appropriately adjusting \(W_{B6}\) and \(W_{B9}\), the nondegenerate \(+1\) eigenstate of \(B_3\),
\begin{equation}
    |b_3\rangle = 0.2298|UH\rangle + 0.7071|UV\rangle + 0.6687|DH\rangle,
\end{equation}
is mapped onto the \(|DH\rangle\) mode, while its two-dimensional orthogonal complement is mapped onto the subspace spanned by the \(|UH\rangle\) and \(|UV\rangle\) modes. The former corresponds to the outcome \(B_3=+1\), whereas the latter corresponds to \(B_3=-1\). The beam displacer \(BD_5\) then separates the outputs corresponding to the two eigenvalues and directs them into two independent state-restoration and second-measurement modules.

In the branch corresponding to the nondegenerate outcome \(B_3=+1\), the half-wave plates \(W_{B18}\) and \(W_{B19}\), together with the beam displacer \(BD_9\) and the fixed half-wave plate \(W_{B20}\), restore the post-measurement path-polarization mode to the state \(|b_3\rangle\). In the branch corresponding to the degenerate outcome \(B_3=-1\), the half-wave plates \(W_{B11}\) and \(W_{B12}\), together with the beam displacer \(BD_6\) and the fixed half-wave plates \(W_{B10}\) and \(W_{B13}\), coherently reconstruct the post-measurement state in the two-dimensional eigenspace defined by the projector \(I-|b_3\rangle\langle b_3|\).

Finally, the two restored branches are sent to two identically structured \(B_4\) measurement modules. In the upper branch, the adjustable half-wave plates \(W_{B14}\) and \(W_{B17}\) implement the \(B_4\) measurement, while \(W_{B15}\) and \(W_{B16}\) remain fixed. In the lower branch, the same \(B_4\) measurement is implemented by the adjustable half-wave plates \(W_{B21}\) and \(W_{B24}\), while \(W_{B22}\) and \(W_{B23}\) remain fixed. In both branches, the half-wave plates are configured to map the nondegenerate \(+1\) eigenstate of \(B_4\),
\begin{equation}
    |b_4\rangle = -0.6015|UH\rangle - 0.4370|UV\rangle + 0.6687|DH\rangle,
\end{equation}
onto the \(|DH\rangle\) mode, while its two-dimensional orthogonal complement is mapped onto the subspace spanned by \(|UH\rangle\) and \(|UV\rangle\). Consequently, in the \(B_3=-1\) branch, the \(B_4=+1\) output is directed to detector \(D_{B3}\), whereas the two \(B_4=-1\) outputs are directed to \(D_{B1}\) and \(D_{B2}\). In the \(B_3=+1\) branch, the \(B_4=+1\) output is directed to \(D_{B6}\), whereas the two \(B_4=-1\) outputs are directed to \(D_{B4}\) and \(D_{B5}\).

The detector assignments for the compatible measurement \(C_3=\{B_3,B_4\}\) are therefore
\[
\begin{aligned}
(-1,-1)&\longleftrightarrow D_{B1},D_{B2},\\
(-1,+1)&\longleftrightarrow D_{B3},\\
(+1,-1)&\longleftrightarrow D_{B4},D_{B5},\\
(+1,+1)&\longleftrightarrow D_{B6},
\end{aligned}
\]
where the first and second entries of each ordered pair denote the outcomes of \(B_3\) and \(B_4\), respectively. The other four KCBS contexts are implemented by reconfiguring the same modules for \(\{B_1,B_2\}\), \(\{B_2,B_3\}\), \(\{B_4,B_5\}\), and \(\{B_5,B_1\}\).

The coincidence counts between the output ports of Alice and Bob would be grouped according to the corresponding measurement outcomes and normalized to obtain the joint probabilities \(P(a,b,b'|A_i,B_j,B_{j+1})\). These probabilities could then be used to reconstruct the extended Hardy witness and the KCBS expression.

\section{Discussion and Conclusion}

In this work, we investigated the relationship between Hardy nonlocality and five-cycle KCBS contextuality within a single bipartite quantum realization. In the standard scenario, we proved that the first two Hardy zero-probability conditions alone are sufficient to enforce \(K\leq3\). This result shows that the standard Hardy--KCBS monogamy originates from a structural relation between the Hardy constraints and Bob's local measurement structure associated with the KCBS cycle.

We further showed that this restriction can be overcome in an extended scenario in which locally compatible measurements are incorporated into the Hardy test. Specifically, the product of the outcomes of the compatible context \(\{B_3,B_4\}\) is admitted as the effective dichotomic observable \(\widetilde B_{34}=B_3B_4\). Using a fixed set of qutrit KCBS measurements together with explicitly constructed qubit--qutrit states and Alice's measurements, we identified a finite parameter region where the Hardy fraction is nonzero while \(K>3\). This construction establishes the coexistence of Hardy nonlocality and KCBS contextuality within the extended measurement scenario. Furthermore, we proposed a polarization--path photonic implementation based on entangled photon pairs and sequential compatible measurements, showing how the required qubit--qutrit states and measurement configurations can be realized in an optical platform.

The comparison between the two scenarios clarifies the operational origin of the Hardy--KCBS monogamy. In the standard test, Bob's measurements appearing in the Hardy constraints are restricted to individual observables belonging to the KCBS cycle. In the extended scenario, the joint output of a compatible measurement context provides an additional effective measurement observable without introducing an additional vertex into the KCBS compatibility graph. Therefore, the two scenarios share the same set of basic KCBS measurements, while differing in whether context-derived joint outputs are allowed to participate in the Hardy nonlocality test. This enlargement of the accessible output structure is the key mechanism that enables the coexistence of Hardy nonlocality and KCBS contextuality in the extended scenario.

More generally, our results show that the coexistence of different quantum resources can depend on the operational structure used for their certification. Even with the same quantum state and the same set of elementary KCBS measurements, the accessible measurement outputs can determine whether Hardy nonlocality and KCBS contextuality can be simultaneously observed. The compatibility-assisted construction introduced here provides one possible route for achieving such coexistence by allowing the Hardy test to access the joint output of a compatible context. The monogamy observed in the standard scenario should therefore be understood as a consequence of the restricted output structure of that measurement scenario, rather than as a fundamental incompatibility between Hardy nonlocality and KCBS contextuality. The proposed photonic implementation offers an experimentally feasible approach for exploring this relationship in optical systems.

\appendix
\section{Proof of the Hardy--KCBS Monogamy in the Standard Scenario}
\label{app:standard_proof}
Inspection of the first two Hardy zero-probability constraints Eqs.~\eqref{sthd1}-\eqref{sthd2} shows that they respectively restrict Bob's conditional statistics after Alice measures \(A_1\) and obtains the outcomes \(+1\) and \(-1\). More specifically, the experimental data can be naturally divided into two conditional branches according to Alice's outcome for \(A_1\). Alice obtains \(+1\) with probability
\begin{equation}
p^{+}=P(+1|A_1),
\end{equation}
in which case the first Hardy constraint forces the outcome of Bob's measurement \(B_1\) to be \(-1\). Alternatively, Alice obtains \(-1\) with probability
\begin{equation}
p^{-}=P(-1|A_1),
\end{equation}
in which case the second Hardy constraint forces the outcome of Bob's measurement \(B_4\) to be \(-1\). We may therefore examine the KCBS value in each conditional branch separately and then obtain Bob's overall KCBS value by averaging the two conditional values with their corresponding probabilities.

Define \(P^{(\pm)}(b,b'|B_j,B_{j+1})\) as Bob's conditional joint probability of obtaining outcomes \(b\) and \(b'\) when jointly measuring \(B_j\) and \(B_{j+1}\), conditioned on Alice obtaining the outcome \(\pm1\) for \(A_1\). The corresponding conditional expectation value and conditional correlation are defined, respectively, as
\begin{equation}
\langle B_j\rangle_{\pm} = \sum_{b=\pm1}b\,P^{(\pm)}(b|B_j),
\end{equation}
and
\begin{equation}
\langle B_jB_{j+1}\rangle_{\pm} = \sum_{b,b'\in\{\pm1\}}b\cdot b'\,P^{(\pm)}(b,b'|B_j,B_{j+1}).
\end{equation}
Here, \(P^{(\pm)}(b|B_j)\) denotes the corresponding marginal distribution. The no-disturbance condition ensures that \(\langle B_j\rangle_{\pm}\) is independent of the compatible measurement context in which \(B_j\) is implemented.

For a joint measurement with binary outcomes, the joint probability can be expressed in terms of the marginal expectation values and the correlation as
\begin{equation}
P^{(\pm)}(b,b'|B_j,B_{j+1})=\frac{1}{4}\left[1+b\langle B_j\rangle_{\pm}+b'\langle B_{j+1}\rangle_{\pm}+b\cdot b'\langle B_jB_{j+1}\rangle_{\pm}\right].
\end{equation}
In particular, the nonnegativity conditions
\begin{subequations}
\begin{align}
P^{(\pm)}(+1,+1|B_j,B_{j+1})&\geq 0,\\
P^{(\pm)}(-1,-1|B_j,B_{j+1})&\geq 0,
\end{align}
\end{subequations}
imply
\begin{equation}
\langle B_jB_{j+1}\rangle_{\pm} \geq -1 + \left|\langle B_j\rangle_{\pm} + \langle B_{j+1}\rangle_{\pm}\right|.
\end{equation}

Consequently, the KCBS values in the two conditional branches,
\begin{equation}
K^{(\pm)} = -\sum_{j=1}^{5}\langle B_jB_{j+1}\rangle_{\pm},
\end{equation}
satisfy
\begin{equation}
K^{(\pm)} \leq 5-\sum_{j=1}^{5}\left|\langle B_j\rangle_{\pm} + \langle B_{j+1}\rangle_{\pm}\right|.
\end{equation}
By the triangle inequality, for any vertex \(k\) of the five-cycle,
\begin{equation}
\begin{aligned}
&\sum_{j=1}^{5}\left|\langle B_j\rangle_{\pm} + \langle B_{j+1}\rangle_{\pm} \right|\\
&\geq \Bigl| \bigl( \langle B_k\rangle_{\pm} + \langle B_{k+1}\rangle_{\pm}\bigr) - \bigl(\langle B_{k+1}\rangle_{\pm} + \langle B_{k+2}\rangle_{\pm}\bigr)\\
&\qquad + \bigl(\langle B_{k+2}\rangle_{\pm} + \langle B_{k+3}\rangle_{\pm}\bigr) - \bigl(\langle B_{k+3}\rangle_{\pm} + \langle B_{k+4}\rangle_{\pm}\bigr)\\
&\qquad + \bigl(\langle B_{k+4}\rangle_{\pm} + \langle B_k\rangle_{\pm}\bigr)\Bigr|\\
&= 2\left|\langle B_k\rangle_{\pm}\right|.
\end{aligned}
\end{equation}

The first Hardy constraint Eq.~\eqref{sthd1} gives
\begin{equation}
P(+1,+1|A_1,B_1) = p^{+}P^{(+)}(+1|B_1) = 0.
\end{equation}
For \(p^{+}>0\), this implies \(P^{(+)}(+1|B_1)=0,\) and hence \(\langle B_1\rangle_{+}=-1.\)
For the conditional branch \(A_1=+1\), choosing \(k=1\) in the above triangle inequality gives
\begin{equation}
\sum_{j=1}^{5} \left| \langle B_j\rangle_{+} + \langle B_{j+1}\rangle_{+} \right| \geq 2\left|\langle B_1\rangle_{+}\right| = 2.
\end{equation}
Therefore,
\begin{equation}
K^{(+)} \leq 5-2=3.
\end{equation}

Similarly, the second Hardy constraint Eq.~\eqref{sthd2} gives
\begin{equation}
P(-1,+1|A_1,B_4) = p^{-}P^{(-)}(+1|B_4) = 0.
\end{equation}
For \(p^{-}>0\), it follows that \(\langle B_4\rangle_{-}=-1.\)
For the conditional branch \(A_1=-1\), choosing \(k=4\) gives
\begin{equation}
\sum_{j=1}^{5} \left| \langle B_j\rangle_{-} + \langle B_{j+1}\rangle_{-}\right|\geq2,
\end{equation}
and therefore
\begin{equation}
K^{(-)} \leq 3.
\end{equation}

Bob's unconditional behavior is the probabilistic mixture of the two conditional behaviors. Consequently,
\begin{equation}
    \langle B_jB_{j+1}\rangle = p^{+}\langle B_jB_{j+1}\rangle_{+} + p^{-}\langle B_jB_{j+1}\rangle_{-}.
\end{equation}
The overall KCBS value therefore satisfies
\begin{equation}
\begin{aligned}
    K
    & = -\sum_{j=1}^{5} \langle B_jB_{j+1}\rangle\\
    & = p^{+}K^{(+)} + p^{-}K^{(-)}\\
    & \leq 3p^{+}+3p^{-}\\
    & = 3,
\end{aligned}
\end{equation}
where \(p^{+}+p^{-}=1\) has been used. Thus, the first two zero-probability constraints of the standard Hardy paradox are already sufficient to enforce the KCBS noncontextual bound
\begin{equation}
K\leq3.
\end{equation}

\begin{backmatter}
\bmsection{Funding}
National Natural Science Foundation of China (12034016, 12205107); Natural Science Foundation of Fujian Province (2026J009054); the National Key Research and Development Program of China (2023YFA1407200); Program for New Century Excellent Talents in University (NCET-13-0495); the Fundamental Research Funds for the Central Universities (ZQN-1206).

\bmsection{Disclosures}
The authors declare no conflicts of interest.

\bmsection{Data availability} 
Data underlying the results presented in this paper are not publicly available at this time but may be obtained from the authors upon reasonable request.

\end{backmatter}


\bibliography{my_ref}

\end{document}